\documentclass[11pt, a4paper]{article}

\usepackage[a4paper, margin=2.3cm]{geometry}
\usepackage[T1]{fontenc}
\usepackage{lmodern}

\usepackage[english]{babel}

\usepackage{amsmath, amssymb, mathtools, mathrsfs}
\usepackage{booktabs}
\usepackage{hyperref}

\hypersetup{
    colorlinks=true,
    linkcolor=blue,
    urlcolor=blue,
    citecolor=blue
}

\renewcommand{\thesection}{\Roman{section}}
\renewcommand{\thesubsection}{\thesection.\Alph{subsection}}

\title{\textbf{Endpoint-Typed Lifted Geometry, Critical-Bundle Transport, and Target-Metric Preservation in Deep Feature Learning}}

\author{Claudio Nordio\\[0.25em]
\small \textit{Independent Researcher}}

\date{December 2, 2026}

\begin{document}

\maketitle

\begin{abstract}
\noindent Building on the collective-field Gram hierarchy of deep ReLU dynamics and the renormalization-group (RG) interpretation of feature learning introduced in previous works \cite{Nordio2026P1,LePeraNordio2026P2}, we construct a strictly typed operator-theoretic and bundle-geometric foundation for the lifted endpoint learning operator. For a fixed-chamber ReLU network across $M$ training samples, we prove that the layerwise neural-tangent contribution lifts to a globally positive semidefinite block-Gram operator $\mathbf{C}_r$ on $\mathscr{H}=\mathbb{R}^M\otimes(V_L\otimes V_0)$, resolving positivity and space-typing ambiguities of off-diagonal cross-sample blocks and providing well-defined local and global tensorial symmetry-breaking order parameters. Separating incoming pullback Grams $G_r^-$ from outgoing push-forward Grams $G_r^+$ via support-restricted polar factorization $J_r=U_r H_r$, we upgrade one-sided metric recursions to exact two-sided congruences, derive synchronized forward and backward discrete Dyson expansions, and establish a symmetry- and positivity-preserving bilateral Lyapunov continuum flow whose tensorial stationarity requires both diagonal gain balance and vanishing off-diagonal eigenvector rotations. At the microscopic level, we show how first-order gradient updates enter the endpoint source through congruence transport without assuming unmasked strain continuity across ReLU gates. We then prove via Riesz functional calculus that covariant stationarity of a gapped target-active operator implies parallel transport of the critical projector $P_r=U_r P_{r-1} U_r^T$, isolate the exact polar intertwining defect $U_r(H_r P_{r-1}-P_{r-1} H_r)$, formulate trace-normalized depth blocking on lifted states together with the conditional linear stability criterion $\rho(D\mathscr{R}_g(\rho_0)|_{\mathrm{traceless},\mathcal{T}})=1$ for a specified differentiable blocking map fixing the target-isotropic state $\rho_0$, and connect conformal transport on a target-anchored critical bundle to local target-metric fidelity $g_{\mathrm{L}}=\tau_{\mathcal{T}} g_{\mathcal{T}}$.
\end{abstract}

\section{Controlled setting and operator-theoretic scope beyond collective closures}
\label{sec:intro}

In fixed-readout ReLU networks trained under gradient descent, eliminating weight updates in favor of collective sample variables exposes a sharp structural threshold in depth: whereas one- and two-hidden-layer dynamics close through scalar overlaps and identity-proportional conjugate responses, starting from depth three intermediate weight-induced pullback Gram metrics $G_\ell^{\alpha\beta}=(W^{(\ell+1)})^T D_{\ell+1}^{\alpha\beta} W^{(\ell+1)}$ inevitably enter the backward conjugate-field recursion \cite{Nordio2026P1}. In a subsequent work \cite{LePeraNordio2026P2}, this hierarchy motivated formulating feature learning as a target-induced geometric instability of a bidirectional learning channel $\mathcal{C}_r=\Sigma_{r\to L}\otimes T_{0\to r-1}$ under a depth-wise renormalization-group (RG) flow.

Advancing from that phenomenological RG picture to a mathematically controlled operator theory requires resolving five structural questions left open in Ref.~\cite{LePeraNordio2026P2}:
\begin{enumerate}
    \item \emph{Multi-sample positivity and global order parameter:} Ref.~\cite{LePeraNordio2026P2} analyzed schematic single-channel blocks and explicitly deferred the normalized multi-sample geometry of $\mathbf{N}_{0,L}$ as an order parameter. Individual off-diagonal sample blocks $\mathcal{C}_r^{\mu\nu}$ ($\mu\neq\nu$) are generally neither symmetric nor positive; positivity belongs to the full block operator on a common endpoint Hilbert space.
    \item \emph{Space typing and two-sided congruence:} Local Jacobians map distinct layer spaces $V_{r-1}\to V_r$. One-sided products such as $(\gamma\mathbb{I}+\omega_F)T$ do not preserve symmetry or positive semidefiniteness when generators and metrics fail to commute, and must be replaced by two-sided congruences.
    \item \emph{Continuum refinement versus coarse-graining:} Taking a continuous-depth limit ($ds\to 0$) to derive a differential depth-profile equation and integrating out degrees of freedom via block coarse-graining ($\mathscr{R}_g$) are distinct operations with non-equivalent stationarity conditions and must be cleanly separated.
    \item \emph{Absence of unmasked strain continuity:} Across ReLU layers, sample-dependent gating and the distinction between masked gradient fields $c_r^\mu$ and pulled-back conjugate fields $b_r^\mu$ prevent the naive layer-to-layer continuity $\mathfrak{F}_r^+=\mathfrak{F}_{r+1}^-$ used in Ref.~\cite{LePeraNordio2026P2}.
    \item \emph{Critical-bundle transport and local target-metric fidelity:} Raw Jacobians attached to different cuts cannot commute because their domains differ; a well-typed coarse-graining map requires partial-isometry synchronization on singular ReLU supports, gap-controlled parallel transport of critical projectors, and an intrinsic connection to the task-induced input metric.
\end{enumerate}

We consider a real feed-forward network with training samples $\mu=1,\ldots,M$. The hidden spaces are denoted by $V_r$ ($r=0,\ldots,L$, with input space $V_0$ and task-output space $V_L$) and reference width scale $N$; widths need not be equal unless stated explicitly. In a fixed ReLU chamber,
\begin{equation}
    J_r^\mu=A_r^\mu W_r:V_{r-1}\longrightarrow V_r,
    \qquad
    A_r^\mu=\operatorname{diag}\!\left(\phi'(\nu_r^\mu)\right),
    \label{eq:masked_jacobian}
\end{equation}
where each sample's mask $A_r^\mu$ is held fixed in time during a local first-order step (while distinct samples $\lambda\neq\mu$ may still activate different masks $A_r^\lambda\neq A_r^\mu$). Mask changes across activation boundaries may be restored separately as discrete jump terms, absorbed into a mask-averaged channel, or smoothed via secant--tangent transport, but they are not part of the controlled fixed-chamber identities proved below.

Let $u_r^\mu\in V_r$ be the forward state and $c_r^\mu\in V_r$ the masked backward field ($A_r^\mu c_r^\mu=c_r^\mu$). With all architecture-dependent width factors absorbed into the learning-rate convention, the first-order layer update reads
\begin{equation}
    \delta W_r
    =-\frac{\eta}{M}\sum_{\mu=1}^{M}
    \Delta^\mu c_r^\mu (u_{r-1}^\mu)^T,
    \label{eq:weight_update_convention}
\end{equation}
where $\Delta^\mu$ is the residual; we reserve $r$ strictly for depth throughout.

This endpoint-typed construction is complementary to established limits: neural-tangent and lazy-training regimes where the kernel is approximately frozen \cite{Jacot2018,Chizat2019}, infinite-width Jacobian-NTK analyses of Jacobian-regularized training \cite{KimYang2024}, dynamical mean-field closures of coupled temporal field statistics \cite{Bordelon2022}, Kronecker-factored parameter curvature approximations \cite{MartensGrosse2015}, variational RG mappings \cite{MehtaSchwab2014}, exact deep linear solutions \cite{Saxe2014}, nonlinear random-matrix theory \cite{Pennington2017}, and empirical weight-Gram spectral diagnostics \cite{MartinMahoney2021,Martin2026,Cha2026}.

\section{Endpoint lifted geometry and exact kernel contraction}
\label{sec:endpoint_geometry}

The relevant operators must first be placed on fixed endpoint spaces so that contributions from layers of arbitrary width live in a single ambient space. For each sample $\mu$, define the cumulative forward transport map
\begin{equation}
    F_{r-1}^\mu=J_{r-1}^\mu\cdots J_1^\mu:V_0\longrightarrow V_{r-1},
    \qquad
    F_0^\mu=\mathbb{I}_{V_0}.
    \label{eq:endpoint_forward_map}
\end{equation}
On the backward side, to maintain exact consistency with the conjugate fields $b_r^\mu$ of Ref.~\cite{Nordio2026P1}, distinguish the unmasked conjugate transport $\widetilde{B}_r^\mu:V_L\to V_r$, satisfying $\widetilde{B}_{j-1}^\mu=(J_j^\mu)^T\widetilde{B}_j^\mu$ ($b_r^\mu=\widetilde{B}_r^\mu b_L$), from the masked backward transport
\begin{equation}
    B_r^\mu:=A_r^\mu\widetilde{B}_r^\mu:V_L\longrightarrow V_r,
    \qquad
    B_{j-1}^\mu=A_{j-1}^\mu W_j^T B_j^\mu,
    \label{eq:endpoint_transports}
\end{equation}
so that the local fields entering Eq.~\eqref{eq:weight_update_convention} are
\begin{equation}
    u_{r-1}^\mu=F_{r-1}^\mu u_0^\mu,
    \qquad
    c_r^\mu=B_r^\mu b_L.
    \label{eq:endpoint_state_transport}
\end{equation}
For a scalar readout, $b_L$ is sample independent, while sample dependence of the local backward fields is carried by $B_r^\mu$ (for vector-valued outputs, $b_L^\mu$ may also carry sample dependence at the readout boundary).

The synchronized endpoint Gram blocks act on $V_0$ and $V_L$, respectively:
\begin{align}
    T_r^{\mu\nu}&=(F_{r-1}^\mu)^T F_{r-1}^\nu\in\operatorname{End}(V_0),\nonumber\\
    \Sigma_r^{\mu\nu}&=(B_r^\mu)^T B_r^\nu\in\operatorname{End}(V_L),
    \label{eq:endpoint_grams}
\end{align}
where $\Sigma_r^{\mu\nu}=(\widetilde{B}_r^\mu)^T D_r^{\mu\nu}\widetilde{B}_r^\nu$ automatically incorporates the co-activation projector $D_r^{\mu\nu}=A_r^\mu A_r^\nu$ of Ref.~\cite{Nordio2026P1}. The layerwise lifted channel block is
\begin{equation}
    \boxed{
    \mathcal{C}_r^{\mu\nu}
    =\Sigma_r^{\mu\nu}\otimes T_r^{\mu\nu}.
    }
    \label{eq:layerwise_channel_typed}
\end{equation}
Equivalently, introducing the lifted transport map
\begin{equation}
    \Phi_r^\mu=B_r^\mu\otimes F_{r-1}^\mu,
    \qquad
    \mathcal{C}_r^{\mu\nu}=(\Phi_r^\mu)^T\Phi_r^\nu,
    \label{eq:block_gram_factorization}
\end{equation}
makes manifest that positivity belongs to the full block operator in sample space, even when off-diagonal cross-sample blocks $\mathcal{C}_r^{\mu\nu}$ ($\mu\neq\nu$) are neither symmetric nor positive on their own. On the endpoint Hilbert space
\begin{equation}
    \mathscr{H}=\mathbb{R}^M\otimes(V_L\otimes V_0),
\end{equation}
the layerwise and global lifted operators are positive semidefinite:
\begin{equation}
    \mathbf{C}_r=\bigl[\mathcal{C}_r^{\mu\nu}\bigr]_{\mu,\nu=1}^{M}\succeq 0,
    \qquad
    \boxed{
    \mathbf{N}_{0,L}
    =\frac{1}{N}\sum_{r=1}^{L}\mathbf{C}_r\succeq 0.
    }
    \label{eq:global_lifted_block}
\end{equation}
For endpoint probe vectors $\zeta^\mu=b_L\otimes u_0^\mu$, the layerwise neural-tangent kernel contribution is the exact contraction
\begin{equation}
    K_r^{\mu\nu}
    =(\zeta^\mu)^T\mathcal{C}_r^{\mu\nu}\zeta^\nu,
    \label{eq:kernel_contraction_exact}
\end{equation}
as proved via isometric row-vectorization in Appendix~\ref{app:block_gram}.

It is instructive to compare $\mathcal{C}_r^{\mu\nu}$ with the Jacobian Neural Tangent Kernel (JNTK) studied in the infinite-width analysis of Jacobian-regularized training by Kim and Yang \cite{KimYang2024}. For two inputs $x,x'$ in the interior of fixed bias-free ReLU chambers and independent output basis probes $e_a,e_b\in V_L$, the layer-$r$ contribution to the vector-output NTK reads $K_r^{ab}(x,x')=(e_a^T\Sigma_r(x,x')e_b)(x^T T_r(x,x')x')$, so the mixed input derivatives satisfy
\[
    \partial_{x_i}\partial_{x'_j}K_r^{ab}(x,x')=\bigl(\Sigma_r(x,x')\bigr)_{ab}\bigl(T_r(x,x')\bigr)_{ij}.
\]
Algebraically, keeping output probes open identifies $\mathcal{C}_r^{\mu\nu}$ with a layerwise mixed-derivative block of the vector-valued local NTK (whereas a fixed scalar readout $b_L$ only observes its contraction with $b_L b_L^T$, i.e., $b_L^T\Sigma_r b_L$). What is distinctive and operationally useful here is resolving this operator cut by cut at finite width, transporting internal strains to the fixed endpoint space $\mathscr{H}$, and adopting its trace-normalized target-projected state as an order-parameter observable of representation shape across depth. Throughout, we distinguish the cut-resolved operator $\mathbf{C}_r$ from the depth-summed operator $\mathbf{N}_{0,L}$: because summing non-commuting positive blocks across cuts can alter eigenspaces, any comparison across cuts, training checkpoints, or coarse-graining scales must explicitly declare which of the two operators is evaluated.

\subsection{Target-active projection and order parameters}
\label{subsec:order_parameter}

Let $\mathbf{P}_{\mathcal{T}}$ be a fixed orthogonal projector on $\mathscr{H}$ during local depth differentiation, with $d_{\mathcal{T}}=\operatorname{Tr}\mathbf{P}_{\mathcal{T}}$ (chosen from endpoint target states, residual-active probes, or an isolated spectral cluster of the lifted operator, assuming $Z_r>0$). For $\mathbf{C}_r$ (and identically for $\mathbf{N}_{0,L}$ with $Z_{\mathcal{N}}=\operatorname{Tr}(\mathbf{P}_{\mathcal{T}}\mathbf{N}_{0,L}\mathbf{P}_{\mathcal{T}})>0$), define
\begin{equation}
    \mathbf{C}_{r,\mathcal{T}}=\mathbf{P}_{\mathcal{T}}\mathbf{C}_r\mathbf{P}_{\mathcal{T}},
    \quad
    Z_r=\operatorname{Tr}(\mathbf{C}_{r,\mathcal{T}}),
    \quad
    \widehat{\mathbf{C}}_{r,\mathcal{T}}=\frac{\mathbf{C}_{r,\mathcal{T}}}{Z_r}.
    \label{eq:normalized_target_block}
\end{equation}
Trace normalization quotients out any common scalar gain on $\operatorname{Ran}\mathbf{P}_{\mathcal{T}}$; consequently, when tracking how much of the total operator weight enters the chosen target sector, the relative visibility fraction $Z_r/\operatorname{Tr}\mathbf{C}_r$ (or $Z_{\mathcal{N}}/\operatorname{Tr}\mathbf{N}_{0,L}$) should be recorded alongside the normalized state $\widehat{\mathbf{C}}_{r,\mathcal{T}}$.

Relative to the uniform target-isotropic reference state $\mathbf{P}_{\mathcal{T}}/d_{\mathcal{T}}$, the full symmetry-breaking order parameter within $\operatorname{Ran}\mathbf{P}_{\mathcal{T}}$ is the traceless symmetric tensor $X_{r,\mathcal{T}}:=\widehat{\mathbf{C}}_{r,\mathcal{T}}-\mathbf{P}_{\mathcal{T}}/d_{\mathcal{T}}$ (and $X_{\mathcal{N},\mathcal{T}}:=\widehat{\mathbf{N}}_{0,L,\mathcal{T}}-\mathbf{P}_{\mathcal{T}}/d_{\mathcal{T}}$), whose squared Frobenius norm defines the scalar anisotropy amplitudes
\begin{equation}
    \boxed{
    \begin{aligned}
    m_{r,\mathcal{T}}^2
    &=\operatorname{Tr}\bigl(X_{r,\mathcal{T}}^2\bigr)
     =\operatorname{Tr}\!\left[
     \left(
     \widehat{\mathbf{C}}_{r,\mathcal{T}}
     -\frac{\mathbf{P}_{\mathcal{T}}}{d_{\mathcal{T}}}
     \right)^2
     \right],\\
    m_{\mathcal{N},\mathcal{T}}^2
    &=\operatorname{Tr}\bigl(X_{\mathcal{N},\mathcal{T}}^2\bigr)
     =\operatorname{Tr}\!\left[
     \left(
     \widehat{\mathbf{N}}_{0,L,\mathcal{T}}
     -\frac{\mathbf{P}_{\mathcal{T}}}{d_{\mathcal{T}}}
     \right)^2
     \right].
    \end{aligned}
    }
    \label{eq:order_parameter}
\end{equation}
At finite $d_{\mathcal{T}}\ge 2$, $m_{r,\mathcal{T}}=0$ characterizes the uniform state on $\operatorname{Ran}\mathbf{P}_{\mathcal{T}}$ and $m_{r,\mathcal{T}}>0$ measures an unequal spectral distribution (whereas choosing $d_{\mathcal{T}}=1$ makes $m_{r,\mathcal{T}}$ vanish identically). Crucially, however, the scalar amplitude $m_{\mathcal{T}}$ captures how much internal anisotropy is present, but discards the orientation of the favored eigenspaces. An elementary two-dimensional example makes this distinction transparent: on $\operatorname{Ran}\mathbf{P}_{\mathcal{T}}\cong\mathbb{R}^2$, consider a $90^\circ$ planar rotation taking $\widehat{\mathbf{C}}_{\mathcal{T}}=\operatorname{diag}(3/4,1/4)$ to $\widehat{\mathbf{C}}'_{\mathcal{T}}=\operatorname{diag}(1/4,3/4)$, for which
\[
m_{\mathcal{T}}^2 = m_{\mathcal{T}}^{\prime\,2} = \frac{1}{8},
\qquad
\bigl\|\widehat{\mathbf{C}}_{\mathcal{T}} - \widehat{\mathbf{C}}'_{\mathcal{T}}\bigr\|_F = \frac{1}{\sqrt{2}}.
\]
Although the scalar amplitude $m_{\mathcal{T}}$ is unchanged, the dominant spectral weight has shifted to the orthogonal direction. Testing coarse-graining invariance or tracking feature alignment across depth therefore requires comparing the full operators $\widehat{\mathbf{C}}_{\mathcal{T}}$ (or $X_{\mathcal{T}}$) in a common reference frame rather than their scalar norms alone. Likewise, observing $m_{\mathcal{T}}>0$ at a single training time leaves open whether the anisotropy was already present at initialization, whether it persists under blocking $\mathscr{R}_g[\widehat{\mathbf{C}}_{\mathcal{T}}]=\widehat{\mathbf{C}}_{\mathcal{T}}$, and whether the fixed point is attractive under perturbations. Finally, because the target explicitly selects active directions during training, symmetry breaking is target induced; a genuinely spontaneous limit requires sending the driving residual field to zero after taking the large-system or coarse-grained limit.

\section{Anisotropic insertions and discrete Dyson transport}
\label{sec:discrete_dyson}

A layer Jacobian $J_j:V_{j-1}\to V_j$ is a typed propagator and is therefore not itself a metric on either layer space. Instead, closing its open indices yields two distinct synchronous endomorphisms: the incoming pullback Gram $G_j^-:=J_j^T J_j\in\operatorname{End}(V_{j-1})$ and the outgoing push-forward Gram $G_j^+:=J_j J_j^T\in\operatorname{End}(V_j)$. Distinguishing them is essential because raw Jacobians attached to different cuts cannot be added or compared before their layer spaces are identified.

At a metric-neutral reference point on the relevant transported supports $\mathsf{S}_{j-1}^-=(\ker J_j)^\perp$ and $\mathsf{S}_j^+=\overline{\operatorname{Ran} J_j}$, write
\begin{align}
    G_j^-=J_j^T J_j
    &=\tau_j\mathbb{I}_{\mathsf{S}_{j-1}^-}+\varepsilon\Omega_j^-,
    \label{eq:local_incoming_metric_neutrality}\\
    G_j^+=J_j J_j^T
    &=\tau_j\mathbb{I}_{\mathsf{S}_j^+}+\varepsilon\Omega_j^+,
    \label{eq:local_outgoing_metric_neutrality}
\end{align}
under perturbative control $\varepsilon\|\tau_j^{-1}\Omega_j^\pm\|\ll 1$. With the support-restricted polar decomposition $J_j=U_j H_j$ (Appendix~\ref{app:critical_bundle_kinematics}), $G_j^-=H_j^2$ and $G_j^+=U_j H_j^2 U_j^T$, so that
\begin{equation}
    \Omega_j^+=U_j\Omega_j^- U_j^T.
    \label{eq:incoming_outgoing_insertion_transport}
\end{equation}

In Eq.~\eqref{eq:endpoint_transports}, the exact backward recursion reads $B_{j-1}=A_{j-1}W_j^T B_j=A_{j-1}J_j^T B_j$ (since $A_j B_j=B_j$). Along a single trajectory (or common chamber) where the vector pulled back from layer $j$ already lies inside the active support of mask $A_{j-1}$ on the output probes considered---that is, $(\mathbb{I}_{V_{j-1}}-A_{j-1})J_j^T B_j=0$, so no backward mask truncation occurs across cut $j-1$---the recursion simplifies to $B_{j-1}=J_j^T B_j$ (note that the naive condition $A_{j-1}\mathsf{S}_{j-1}^+=\mathsf{S}_{j-1}^+$ on $\mathsf{S}_{j-1}^+=\operatorname{Ran}(A_{j-1}W_{j-1})$ holds tautologically and does not by itself control $J_j^T B_j$). Under this non-truncation condition, the endpoint metrics obey two-sided congruence recursions in opposite directions:
\begin{align}
    F_j&=J_j F_{j-1},
    &\qquad
    T_{j+1}&=F_j^T F_j=F_{j-1}^T G_j^- F_{j-1},
    \label{eq:exact_pullback_recursion}\\
    B_{j-1}&=J_j^T B_j,
    &\qquad
    \Sigma_{j-1}&=B_{j-1}^T B_{j-1}=B_j^T G_j^+ B_j.
    \label{eq:exact_pushforward_recursion}
\end{align}
Every congruence $T\mapsto P^T T P$ identically preserves symmetry and positive semidefiniteness even when propagators and metrics fail to commute. Separating scalar gains from frame alignment via the cumulative background partial isometries
\begin{align}
    U_{0\to j-1}
    &=U_{j-1}\cdots U_1:V_0\longrightarrow V_{j-1},
    \nonumber\\
    U_{j\to L}
    &=U_L\cdots U_{j+1}:V_j\longrightarrow V_L,
    \label{eq:forward_backward_background_isometries}
\end{align}
with empty products equal to the identity, places every local insertion in a fixed input or output frame without importing the distortion carried by $H_j$. As derived in Appendix~\ref{app:dyson}, the controlled first-order discrete Dyson expansions read
\begin{align}
    T_{r+1}
    &=\left(\prod_{m=1}^{r}\tau_m\right)
    \Biggl[
    T_1+\varepsilon\sum_{j=1}^{r}\tau_j^{-1}
    U_{0\to j-1}^T\Omega_j^- U_{0\to j-1}
    +O(\varepsilon^2)
    \Biggr],
    \label{eq:controlled_dyson_expansion}\\
    \Sigma_r
    &=\left(\prod_{m=r+1}^{L}\tau_m\right)
    \Biggl[
    \Sigma_L+\varepsilon\sum_{j=r+1}^{L}\tau_j^{-1}
    U_{j\to L}\Omega_j^+ U_{j\to L}^T
    +O(\varepsilon^2)
    \Biggr],
    \label{eq:controlled_backward_dyson_expansion}
\end{align}
where $T_1$ and $\Sigma_L$ are the endpoint reference metrics. Once total scalar transmission is factored out, each insertion $\Omega_j^\pm$ is weighted by $\tau_j^{-1}$: a small $\tau_j$ acts as a geometric bottleneck producing a magnified relative endpoint deformation, while tightening the perturbative bound $\varepsilon\|\tau_j^{-1}\Omega_j^\pm\|\ll 1$.

\section{Metric-preserving bilateral flow and normalized beta function}
\label{sec:bilateral_flow}

We now take a continuous-depth refinement limit ($ds\to 0$) of the finite-step congruences of Sec.~\ref{sec:discrete_dyson}. It is important to emphasize the physical meaning of this limit: continuous-depth refinement takes a finer description along the cut coordinate $s$ without integrating out degrees of freedom and without performing RG block coarse-graining. Let $\bar{F}(s)$ and $\bar{B}(s)$ denote the cumulative forward and backward maps after synchronizing moving cut spaces to fixed nondegenerate endpoint reference supports $E_0\subseteq V_0$ and $E_L\subseteq V_L$ (under the fiber-preservation and nondegeneracy hypotheses stated explicitly in Appendix~\ref{app:continuum_lyapunov}). Define the induced right endpoint increments by
\begin{align}
    \bar{F}(s+ds)
    &=\bar{F}(s)\,\mathcal{P}_F(s+ds,s),\nonumber\\
    \bar{B}(s+ds)
    &=\bar{B}(s)\,\mathcal{P}_B(s+ds,s)^{-1}.
    \label{eq:endpoint_increment_definition}
\end{align}
Assuming a smooth refinement family along which $\mathcal{P}_{F,B}(s+ds,s)=\mathbb{I}+A_{F,B}(s)\,ds+o(ds)$, the continuous endpoint generators are the right logarithmic derivatives on the retained nondegenerate supports:
\begin{align}
    A_F(s)
    &=\lim_{ds\to 0}\frac{\mathcal{P}_F(s+ds,s)-\mathbb{I}}{ds}
      =\bar{F}(s)^{-1}\partial_s\bar{F}(s),
    \label{eq:AF_definition}\\
    A_B(s)
    &=\lim_{ds\to 0}\frac{\mathcal{P}_B(s+ds,s)-\mathbb{I}}{ds}
      =-\bar{B}(s)^{-1}\partial_s\bar{B}(s).
    \label{eq:AB_definition}
\end{align}
The generators $A_F\in\operatorname{End}(E_0)$ and $A_B\in\operatorname{End}(E_L)$ are endpoint-frame objects induced by accumulated transport rather than local polar factors $H_j$; Appendix~\ref{app:continuum_lyapunov} proves their exact relation to discrete Jacobians for arbitrary $\dim V_0$ and $\dim V_L$.

Advancing the cut appends an infinitesimal segment to forward survival while removing one from downstream visibility, yielding the direct and inverse congruences
\begin{align}
    T(s+ds)
    &=\mathcal{P}_F(s+ds,s)^T\,T(s)\,\mathcal{P}_F(s+ds,s),
    \label{eq:infinitesimal_forward_congruence}\\
    \Sigma(s+ds)
    &=\mathcal{P}_B(s+ds,s)^{-T}\,\Sigma(s)\,\mathcal{P}_B(s+ds,s)^{-1},
    \label{eq:infinitesimal_backward_congruence}
\end{align}
whose first-order expansion gives the bilateral Lyapunov equations
\begin{align}
    \partial_s T
    &=A_F^T T+T A_F,
    \label{eq:bilateral_T}\\
    \partial_s \Sigma
    &=-\bigl(A_B^T\Sigma+\Sigma A_B\bigr).
    \label{eq:bilateral_Sigma}
\end{align}
Unlike the one-sided differential ansatz of Ref.~\cite{LePeraNordio2026P2}, Eqs.~\eqref{eq:bilateral_T}--\eqref{eq:bilateral_Sigma} identically preserve symmetry and positive semidefiniteness.

Decomposing $A_F=\gamma_F\mathbb{I}+\omega_F$ and $A_B=\gamma_B\mathbb{I}+\omega_B$, the bilateral anisotropic endpoint sources read
\begin{equation}
    S_F=\omega_F^T T+T\omega_F,
    \qquad
    S_B=\omega_B^T\Sigma+\Sigma\omega_B.
    \label{eq:SF_SB_definition}
\end{equation}
For a single-channel factorized block $\mathcal{C}=\Sigma\otimes T$,
\begin{equation}
    \partial_s\mathcal{C}
    =2(\gamma_F-\gamma_B)\mathcal{C}+\mathscr{S},
    \qquad
    \boxed{
    \mathscr{S}=\Sigma\otimes S_F-S_B\otimes T.
    }
    \label{eq:typed_anisotropic_source}
\end{equation}
When aggregating across multiple samples into $\partial_s\mathbf{C}=\Gamma(s)\mathbf{C}+\mathbf{S}$, $\Gamma(s)$ denotes a scalar dilation rate common to all sample blocks, while any sample-dependent scalar gain differences $(\gamma_F^\mu+\gamma_F^\nu-\gamma_B^\mu-\gamma_B^\nu)-\Gamma(s)$ are absorbed into the operatorial source $\mathbf{S}$. Holding $\mathbf{P}_{\mathcal{T}}$ fixed, the normalized tensorial depth-profile beta function is
\begin{equation}
    \boxed{
    \boldsymbol{\beta}_{\mathcal{T}}
    :=s\,\partial_s\widehat{\mathbf{C}}_{\mathcal{T}}
    =s\left[
    \frac{\mathbf{P}_{\mathcal{T}}\mathbf{S}\mathbf{P}_{\mathcal{T}}}{Z}
    -\widehat{\mathbf{C}}_{\mathcal{T}}
    \operatorname{Tr}\!\left(
    \frac{\mathbf{P}_{\mathcal{T}}\mathbf{S}\mathbf{P}_{\mathcal{T}}}{Z}
    \right)
    \right],
    }
    \label{eq:normalized_tensor_beta}
\end{equation}
where the common scalar rate $\Gamma(s)$ cancels identically, while moving-projector derivatives $\dot{\mathbf{P}}_{\mathcal{T}}$ are derived in Appendix~\ref{app:isotropic_cancellation}.

\subsection{Spectral beta function and full tensorial stationarity}
\label{subsec:spectral_beta}

Let $\widehat{\mathbf{C}}_{\mathcal{T}}$ be self-adjoint and let $\hat{\nu}_k$ be a simple isolated eigenvalue with normalized eigenvector $v_k$. Then
\begin{equation}
    \beta_k
    :=s\,\partial_s\log\hat{\nu}_k
    =\frac{s}{\hat{\nu}_k}
    \langle v_k,\partial_s\widehat{\mathbf{C}}_{\mathcal{T}}v_k\rangle.
    \label{eq:spectral_beta_general}
\end{equation}
Along a stationary depth profile, $\beta_k=0$ freezes the normalized eigenvalues, whereas full tensorial stationarity $\boldsymbol{\beta}_{\mathcal{T}}=0$ additionally requires the off-diagonal components to vanish,
\begin{equation}
    \langle v_i,\boldsymbol{\beta}_{\mathcal{T}}v_j\rangle=0
    \qquad (i\neq j),
    \label{eq:offdiagonal_beta_condition}
\end{equation}
suppressing persistent isospectral rotations of the eigenbasis.

On an isolated factorized matched mode $v_k=e_k\otimes f_k$ ($\nu_k=\sigma_k\tau_k$), defining the relative endpoint gains
\begin{equation}
    g_k^F=\frac{\langle f_k,S_F f_k\rangle}{\langle f_k,T f_k\rangle},
    \qquad
    g_k^B=\frac{\langle e_k,S_B e_k\rangle}{\langle e_k,\Sigma e_k\rangle},
    \label{eq:relative_endpoint_gains}
\end{equation}
gives $\langle v_k,\mathscr{S} v_k\rangle/\nu_k=g_k^F-g_k^B$, whence (see Appendix~\ref{app:two_mode} for an explicit two-mode check)
\begin{equation}
    \boxed{
    \beta_k
    =s\bigl(g_k^F-g_k^B-\bar{g}_{\mathcal{T}}\bigr),
    }
    \qquad
    \bar{g}_{\mathcal{T}}=\operatorname{Tr}\!\left(\frac{\mathbf{P}_{\mathcal{T}}\mathbf{S}\mathbf{P}_{\mathcal{T}}}{Z}\right).
    \label{eq:centered_endpoint_mismatch}
\end{equation}

\section{Microscopic first-order strains and endpoint beta forcing}
\label{sec:microscopic_strains}

We now identify how a single gradient-descent step at layer $r$ generates synchronous metric strains while avoiding untyped local-to-endpoint multiplications. Staying in a fixed chamber holds each sample's mask $A_r^\lambda$ fixed during the step, yet distinct samples $\lambda\neq\mu$ in a batch generally activate distinct masks. Evaluating the incoming and outgoing self-Grams $G_r^{-,\lambda}=(J_r^\lambda)^T J_r^\lambda\in\operatorname{End}(V_{r-1})$ and $G_r^{+,\lambda}=J_r^\lambda(J_r^\lambda)^T\in\operatorname{End}(V_r)$ along a probed sample trajectory $\lambda$ therefore uses $\delta J_r^\lambda=A_r^\lambda\delta W_r$. Setting $d_{r}^{\lambda\mu}:=A_r^\lambda c_r^\mu$ (which carries the double mask $A_r^\lambda A_r^\mu$ since $A_r^\mu c_r^\mu=c_r^\mu$), $b_{r-1}^{\lambda\mu}:=(J_r^\lambda)^T d_r^{\lambda\mu}=W_r^T A_r^\lambda c_r^\mu$, and $v_r^{\lambda\mu}:=J_r^\lambda u_{r-1}^\mu$, Eq.~\eqref{eq:weight_update_convention} yields to first order in $\eta$:
\begin{align}
    \delta G_r^{-,\lambda}
    &=-\frac{\eta}{M}\sum_{\mu=1}^{M}\Delta^\mu
    \Bigl[
    u_{r-1}^\mu(b_{r-1}^{\lambda\mu})^T
    +b_{r-1}^{\lambda\mu}(u_{r-1}^\mu)^T
    \Bigr]+O(\eta^2),
    \label{eq:local_incoming_strain}\\
    \delta G_r^{+,\lambda}
    &=-\frac{\eta}{M}\sum_{\mu=1}^{M}\Delta^\mu
    \Bigl[
    d_r^{\lambda\mu}(v_r^{\lambda\mu})^T
    +v_r^{\lambda\mu}(d_r^{\lambda\mu})^T
    \Bigr]+O(\eta^2).
    \label{eq:local_outgoing_strain}
\end{align}
For a single sample ($\lambda=\mu$) or a batch sharing a common mask $A_r^\lambda\equiv A_r$ at layer $r$, one has $d_r^{\lambda\mu}=c_r^\mu$, $b_{r-1}^{\lambda\mu}=b_{r-1}^\mu$, and $v_r^{\lambda\mu}=u_r^\mu$. Keeping $\lambda$ explicit is essential whenever masks differ: for instance, if $W_r=\mathbb{I}_2$, $u_{r-1}^1=(1,-1)^T$, $u_{r-1}^2=(-1,1)^T$ (so $A_r^1=\operatorname{diag}(1,0)$ and $A_r^2=\operatorname{diag}(0,1)$), and only sample $\mu=2$ has a nonzero residual with $c_r^2=e_2$, then $A_r^1\delta W_r=0$ and both $\delta G_r^{\pm,1}$ vanish identically at $O(\eta)$, as Eqs.~\eqref{eq:local_incoming_strain}--\eqref{eq:local_outgoing_strain} correctly capture via $d_r^{12}=A_r^1 e_2=0$.

Whereas $\delta W_r:V_{r-1}\to V_r$ is asynchronous, Eqs.~\eqref{eq:local_incoming_strain}--\eqref{eq:local_outgoing_strain} are synchronous endomorphisms on single layer spaces. Given local target-active projectors $P_{r-1,\mathcal{T}}$ and $P_{r,\mathcal{T}}$ (suppressing the probed index $\lambda$ below for readability), trace removal is performed after projection:
\begin{equation}
    \Pi_{P,0}(X)
    :=P\operatorname{Sym}(X)P
    -\frac{\operatorname{Tr}(P\operatorname{Sym}(X)P)}{\operatorname{Tr} P}\,P,
    \label{eq:projected_traceless_map}
\end{equation}
yielding the local anisotropic strain increments
\begin{equation}
    \mathfrak{F}_r^-=\Pi_{P_{r-1,\mathcal{T}},0}(\delta G_r^-),
    \qquad
    \mathfrak{F}_r^+=\Pi_{P_{r,\mathcal{T}},0}(\delta G_r^+).
    \label{eq:local_projected_strains}
\end{equation}
The antisymmetric part of $(J_r^\lambda)^T\delta J_r^\lambda$ may generate a frame rotation, which we do not call a gauge symmetry without an explicitly specified reparametrization group.

Local strains cannot multiply endpoint metrics directly; transporting the layer-$r$ strain contribution to $V_0$ and $V_L$ by congruence while holding the remaining layer factors fixed defines the partial one-step congruence-transported strain increments:
\begin{equation}
    \delta S_r^F=(F_{r-1})^T\mathfrak{F}_r^- F_{r-1},
    \qquad
    \delta S_r^B=(B_r)^T\mathfrak{F}_r^+ B_r,
    \label{eq:endpoint_transported_strains}
\end{equation}
and the corresponding partial layer-$r$ increment of the lifted source structure,
\begin{equation}
    \boxed{
    \delta\mathscr{S}_r^{\mathrm{end}}
    =\Sigma_r\otimes\delta S_r^F-\delta S_r^B\otimes T_r.
    }
    \label{eq:endpoint_source_from_local_strain}
\end{equation}
Note that a total temporal increment $\delta\mathscr{S}$ across a full network update also includes the concurrent variations of $F_{r-1}$, $B_r$, $\Sigma_r$, $T_r$, and any moving projectors; interpreting the temporal accumulation of Eqs.~\eqref{eq:endpoint_transported_strains}--\eqref{eq:endpoint_source_from_local_strain} as feeding the spatial profile source $\mathscr{S}$ of Eq.~\eqref{eq:typed_anisotropic_source} is a pre-DMFT physical picture to be closed dynamically.

\subsection{Local curvature defect without unmasked continuity}
\label{subsec:curvature_defect}

If layer $r$ is metric neutral on its local critical sector, $P_{r-1,\mathcal{T}}H_r^2 P_{r-1,\mathcal{T}}\simeq\tau_r P_{r-1,\mathcal{T}}$, comparing the outgoing strain with the transported incoming strain defines the local curvature-like defect:
\begin{equation}
    \boxed{
    \mathcal{K}_r^+
    =\Pi_{P_{r,\mathcal{T}},0}
    \left[
    \mathfrak{F}_r^+-\tau_r^{-1}J_r\mathfrak{F}_r^- J_r^T
    \right].
    }
    \label{eq:local_curvature_defect}
\end{equation}
Flatness ($\mathcal{K}_r^+=0$) means that the shape-changing target-active part of this defect vanishes, not that the learned strain itself is zero. Crucially, unlike Ref.~\cite{LePeraNordio2026P2}, we do not assume the unmasked continuity identity $\mathfrak{F}_r^+=\mathfrak{F}_{r+1}^-$: ReLU masking ($d_r^{\lambda\mu}=A_r^\lambda c_r^\mu$ in $\delta G_r^{+,\lambda}$ versus $b_r^{\lambda\mu}$ in $\delta G_{r+1}^{-,\lambda}$) prevents exact cross-gate continuity in general.

\section{Critical-bundle transport, coarse-graining, and linear stability criterion}
\label{sec:critical_bundle_main}

The rigorous replacement for raw Jacobian commutation is parallel transport of the critical spectral projector. Let $\widehat{\mathcal{A}}_r$ be a synchronized self-adjoint target-active operator on the nondegenerate polar support $\mathsf{R}_r$ (Appendix~\ref{app:critical_bundle_kinematics}), with an isolated critical cluster separated by a spectral gap $\Delta_{\mathrm{gap}}(r)>0$ and projector $P_r$. Under covariant stationarity $\widehat{\mathcal{A}}_r=U_r\widehat{\mathcal{A}}_{r-1}U_r^T$, Riesz functional calculus (Appendix~\ref{app:critical_bundle_stability}) yields
\begin{equation}
    \boxed{
    P_r=U_r P_{r-1} U_r^T.
    }
    \label{eq:parallel_projector_main}
\end{equation}
Parallel transport fixes which directions remain critical across adjacent cuts, whereas preservation of the fiber $E_r=\operatorname{Ran} P_r$ by the full Jacobian $J_r=U_r H_r$ is controlled by the exact intertwining defect
\begin{equation}
    J_r P_{r-1}-P_r J_r=U_r[H_r,P_{r-1}].
    \label{eq:intertwining_defect_main}
\end{equation}
Thus $[H_r,P_{r-1}]=0$ is the additional polar hypothesis required for critical-sector invariance. When $[H_r,P_{r-1}]=0$ holds together with the projected conformal compression $P_{r-1}H_r^2 P_{r-1}=\tau_r P_{r-1}$ ($\tau_r>0$, hence $H_r P_{r-1}=\sqrt{\tau_r}\,P_{r-1}$), the restricted Jacobian reduces to uniform scalar dilation times parallel transport:
\begin{equation}
    J_r|_{E_{r-1}}=\sqrt{\tau_r}\,U_r|_{E_{r-1}}.
    \label{eq:strong_jacobian_result_main}
\end{equation}
Notice that compression of $H_r^2$ on $P_{r-1}$ must always be read jointly with $[H_r,P_{r-1}]=0$ to guarantee Eq.~\eqref{eq:strong_jacobian_result_main}. Under Eq.~\eqref{eq:strong_jacobian_result_main}, the synchronized Grams $\overline{G}_r=U_{0\to r-1}^T G_r^- U_{0\to r-1}$ satisfy $P_0\overline{G}_r P_0=\tau_r P_0$ and therefore commute automatically on $P_0$ in every dimension $d_{\mathcal{T}}\ge 1$; an independent projected commutation condition $P_0[\overline{G}_r,\overline{G}_s]P_0=0$ (for $d_{\mathcal{T}}>1$) only arises under weaker non-conformal hypotheses where $[H_r,P_{r-1}]=0$ holds without scalar proportionality on $E_{r-1}$.

Synchronizing $J_r$ to the common fiber reference space $\mathsf{R}_0$ via
\begin{equation}
    \overline{J}_r=U_{0\to r}^T J_r U_{0\to r-1}\in\operatorname{End}(\mathsf{R}_0)
    \label{eq:synchronized_jacobian_main}
\end{equation}
yields a well-typed linear transport action on local traceless deformations $X\in\operatorname{Sym}_0(E_0)$ ($E_0=\operatorname{Ran} P_0\subseteq\mathsf{R}_0$):
\begin{equation}
    \mathscr{L}_r[X]
    =\Pi_{P_0,0}\!\left[
    \tau_r^{-1}\overline{J}_r X\overline{J}_r^T
    \right].
    \label{eq:well_typed_coarse_graining}
\end{equation}
Because $\mathscr{L}_r[X]$ already has zero trace on $P_0$, Eq.~\eqref{eq:well_typed_coarse_graining} acts directly on tangent perturbations rather than on trace-one density states (whose normalization must precede linearization), and acts on the single-cut fiber $\mathsf{R}_0$ rather than on the sample-lifted space $\mathscr{H}$.

To construct an explicit coarse-graining map on normalized lifted states on $\mathscr{H}_{\mathcal{T}}=\operatorname{Ran}\mathbf{P}_{\mathcal{T}}$, let $\mathcal{B}_g$ be a specified positive (e.g., linear completely positive) block coarse-graining map on the target-projected lifted space (incorporating block composition, coupling renormalization, and any synchronization map to $\mathscr{H}_{\mathcal{T}}$) such that $\operatorname{Tr}\mathcal{B}_g(\rho)>0$ on the state domain considered, and define
\begin{equation}
    \mathscr{R}_g(\rho)
    :=\frac{\mathcal{B}_g(\rho)}{\operatorname{Tr}\mathcal{B}_g(\rho)},
    \qquad
    \rho_0:=\frac{\mathbf{P}_{\mathcal{T}}}{d_{\mathcal{T}}}.
    \label{eq:normalized_blocking_state_map}
\end{equation}
Whether $\mathscr{R}_g$ is non-invertible depends on the effective map $\mathcal{B}_g$ and its chosen domain (for instance, mask projections typically create nontrivial kernels on bulk directions, whereas restriction to an unmasked conformal critical fiber can remain invertible). Moreover, depth-profile uniformity ($\partial_s\widehat{\mathbf{C}}_{\mathcal{T}}=0$ at fixed resolution) and genuine RG scale invariance ($\mathscr{R}_g(\widehat{\mathbf{C}}_{\mathcal{T},\star})=\widehat{\mathbf{C}}_{\mathcal{T},\star}$) are inequivalent conditions.

\subsection{Conditional linear stability criterion on normalized lifted states}
\label{subsec:instability_threshold}

Suppose $\mathscr{R}_g$ in Eq.~\eqref{eq:normalized_blocking_state_map} is differentiable at the target-isotropic state $\rho_0$ and fixes it, $\mathscr{R}_g(\rho_0)=\rho_0$. When $\mathcal{B}_g$ is linear with $z_0:=\operatorname{Tr}\mathcal{B}_g(\rho_0)>0$, quotient differentiation on the traceless tangent space $X\in\operatorname{Sym}_0(\mathscr{H}_{\mathcal{T}})$ ($\operatorname{Tr} X=0$) places trace subtraction in its exact tangent position:
\begin{equation}
    D\mathscr{R}_g(\rho_0)[X]
    =\frac{\mathcal{B}_g(X)-\rho_0\operatorname{Tr}\mathcal{B}_g(X)}{z_0},
    \qquad
    \delta\widehat{\mathbf{C}}'_{\mathcal{T}}
    =D\mathscr{R}_g(\rho_0)[\delta\widehat{\mathbf{C}}_{\mathcal{T}}]
     +O\bigl(\|\delta\widehat{\mathbf{C}}_{\mathcal{T}}\|^2\bigr).
    \label{eq:linearized_coarse_graining}
\end{equation}
For such a specified differentiable blocking map fixing $\rho_0$, linear stability under iterated blocking is governed by the spectral radius on $\operatorname{Sym}_0(\mathscr{H}_{\mathcal{T}})$: if $\rho(D\mathscr{R}_g(\rho_0)|_{\mathrm{traceless},\mathcal{T}})<1$, small target-active anisotropies decay linearly; if $\rho(D\mathscr{R}_g(\rho_0)|_{\mathrm{traceless},\mathcal{T}})>1$, $\rho_0$ is linearly unstable. Consequently, when multipliers vary continuously with $g$ out of the linearly stable regime, loss of linear stability requires a multiplier to reach the unit circle:
\begin{equation}
    \boxed{
    \rho\!\left(D\mathscr{R}_g(\rho_0)\big|_{\mathrm{traceless},\mathcal{T}}\right)=1.
    }
    \label{eq:instability_threshold}
\end{equation}
For a positive linear blocking map whose trace normalization fixes the isotropic state, the tangent map is nonexpansive in spectral oscillation. An unstable multiplier therefore requires going beyond this linear positive class. At the marginal value $\rho=1$ alone, linearization is inconclusive without higher-order or dynamical information---for example, in the synchronized conformal limit of Eq.~\eqref{eq:strong_jacobian_result_main}, $\mathscr{L}_r[X]=X$ is the identity on all traceless deformations, so unit eigenvalues reflect neutral conformal preservation rather than a bifurcation by themselves. Determining whether gradient descent drives $g$ across Eq.~\eqref{eq:instability_threshold} requires a dynamical theory or numerical measurement, and remains distinct from temporal freeze at interpolation ($\Delta^\mu\to 0$).

\subsection{Conditional scaling laws and phenomenological layers}
\label{subsec:conditional_scaling}

With the operator foundation in place, the phenomenological scaling relations introduced in Ref.~\cite{LePeraNordio2026P2} acquire sharp conditional scope:
\begin{enumerate}
    \item \emph{Rank power laws:} At a non-trivial fixed point with $\nu_k(bs)\simeq b^{-z_{\mathcal{N}}}\nu_k(s)$, if active modes admit a scale-free counting measure $n\mapsto b^{d_{\mathrm{eff}}}n$, then $N_>(\nu)\sim\nu^{-d_{\mathrm{eff}}/z_{\mathcal{N}}}$ and rank-ordered eigenvalues obey
    \begin{equation}
        \nu_a\sim a^{-p_{\mathcal{N}}},
        \qquad
        p_{\mathcal{N}}=\frac{z_{\mathcal{N}}}{d_{\mathrm{eff}}},
        \label{eq:rank_power_law}
    \end{equation}
    over a measured window $a_{\min}\le a\le a_{\max}\le d_{\mathcal{T}}$ (leaving open the behavior of the residual tail and normalization outside that window).
    \item \emph{Matched exponent addition:} In a common parallel-transported basis where $T f_k=\tau_k f_k\sim k^{-p_F}$ and $\Sigma e_k=\sigma_k e_k\sim k^{-p_B}$, restricting to the paired diagonal modes $v_k=e_k\otimes f_k$ ordered by their shared index $k$ gives $\nu_k=\sigma_k\tau_k\sim k^{-(p_F+p_B)}$ and hence $p_{\mathrm{learn}}=p_F+p_B$ (whereas the full tensor product space contains all off-diagonal pairs $e_i\otimes f_j$ with $(i,j)$ two-index counting, which alters global rank asymptotics unless projected onto the matched sector). While $e_k\otimes f_k$ itself is tensorially factorized, genuine non-separable coupling arises from non-factorized target projections, depth sums in $\mathbf{N}_{0,L}$, or cross-sample couplings.
    \item \emph{Weight-Gram coherence and Kesten tails:} Since $\langle\delta W_r,pq^T\rangle_F=-(\eta/M)\sum_\mu\Delta^\mu(p^T c_r^\mu)(q^T u_{r-1}^\mu)$, empirical weight Grams $W_r^T W_r$ \cite{MartinMahoney2021,Martin2026} inherit the channel power law as a falsifiable temporal-coherence hypothesis rather than an automatic theorem. Likewise, in the positive stochastic Kesten recursion $\nu_{n+1}=A_n\nu_n+B_n$ with i.i.d.\ pairs $(A_n,B_n)$ satisfying $\mathbb{E}\log A<0$, $\mathbb{E}[A^p]=1$, non-arithmeticity of $\log A$, and non-degenerate $B$ (Appendix~\ref{app:kesten}) \cite{Kesten1973}, the primary renewal theorem yields the tail $\mathbb{P}(\nu>x)\sim C x^{-p}$ ($p=-2m/v$ for $\log A\sim\mathcal{N}(m,v)$); under additional density regularity (e.g., an ultimately monotone density), this corresponds to $\rho(\nu)\sim\nu^{-\alpha_{\mathrm{HT}}}$ with $\alpha_{\mathrm{HT}}=1+p$, where $p=1$ ($\alpha_{\mathrm{HT}}=2$) marks first-moment multiplicative marginality in that i.i.d.\ stochastic model.
\end{enumerate}

\section{Target-induced metric preservation and local target-metric fidelity}
\label{sec:target_metric_preservation}

The conformal critical-bundle reduction~\eqref{eq:strong_jacobian_result_main} clarifies how feature learning can strongly break Euclidean isotropy while locally preserving task geometry. Let $f_\star:\mathcal{M}\to\mathcal{Y}$ be a differentiable local target relation on a data manifold $\mathcal{M}$ (or a smooth score/margin embedding for discrete labels), with tangent map $\mathcal{J}_\star(z)=Df_\star(z)$ locally Lipschitz (e.g., $f_\star\in C^2$). For a small displacement $\delta z\in T_z\mathcal{M}$,
\begin{equation}
    \|f_\star(z+\delta z)-f_\star(z)\|^2
    =\langle\delta z,g_{\mathcal{T}}(z)\,\delta z\rangle+O(\|\delta z\|^3)
    \label{eq:target_induced_distance}
\end{equation}
(reducing to $o(\|\delta z\|^2)$ if $f_\star$ is merely differentiable at $z$), where the positive semidefinite \emph{target-induced metric} and its positive definite \emph{target-active tangent space} (of dimension $K=\dim E_{\mathcal{T}}(z)$ and input-tangent projector $P_{\mathcal{T}}(z)$, distinct from the sample-lifted projector $\mathbf{P}_{\mathcal{T}}$ on $\mathscr{H}$ of Sec.~\ref{subsec:order_parameter}) are
\begin{equation}
    \boxed{
    g_{\mathcal{T}}(z)=\mathcal{J}_\star(z)^T\mathcal{J}_\star(z),
    }
    \qquad
    E_{\mathcal{T}}(z):=(\ker\mathcal{J}_\star(z))^\perp=\operatorname{Ran} g_{\mathcal{T}}(z).
    \label{eq:target_induced_metric}
\end{equation}
Directions in $\ker g_{\mathcal{T}}=\ker\mathcal{J}_\star$ do not change the target to first order and are locally task-null.

Let $f$ denote the learned network map with synchronized tangent map $\mathcal{J}(z)=Df(z)$ and active pullback metric $g_{\mathrm{L}}(z):=(\mathcal{J}|_{E_{\mathcal{T}}})^T(\mathcal{J}|_{E_{\mathcal{T}}})$. Local target-metric fidelity---that is, faithful local reproduction of the target quadratic sensitivity structure modulo a common output scale $\tau_{\mathcal{T}}>0$ (quotiented out by trace normalization)---is expressed by
\begin{equation}
    \boxed{
    g_{\mathrm{L}}(z)=\tau_{\mathcal{T}} g_{\mathcal{T}}(z)
    \quad\text{on }E_{\mathcal{T}}(z).
    }
    \label{eq:target_metric_conformal_preservation}
\end{equation}
Note that for a rank-one target ($K=\dim E_{\mathcal{T}}(z)=1$, such as a scalar output with $\mathcal{J}_\star(z)\neq 0$), any positive pullback metric $g_{\mathrm{L}}(z)>0$ on the one-dimensional active line is automatically proportional to $g_{\mathcal{T}}(z)$ once $\tau_{\mathcal{T}}>0$ is free; internal shape fidelity becomes a non-trivial geometric constraint for $K=\dim E_{\mathcal{T}}(z)\ge 2$ (multi-output tasks, local score embeddings, or multi-probe submanifolds). Furthermore, conformal transport along a critical bundle provides the layer-to-layer metric-preserving mechanism, whereas identifying the transported metric with $g_{\mathcal{T}}(z)$ in Eq.~\eqref{eq:target_metric_conformal_preservation} additionally requires boundary target anchoring at the input and output ends of the bundle; finally, Eq.~\eqref{eq:target_metric_conformal_preservation} is a local differential-geometric fidelity property on $E_{\mathcal{T}}(z)$ rather than a standalone statistical theorem on out-of-sample generalization error.

In target-whitened coordinates $\xi=g_{\mathcal{T}}^{1/2}\delta z$, defining the target-normalized tangent map $\widetilde{\mathcal{J}}_{\mathcal{T}}:=\mathcal{J}|_{E_{\mathcal{T}}}g_{\mathcal{T}}^{-1/2}$ and the relative metric
\begin{equation}
    R_{\mathcal{T}}:=g_{\mathcal{T}}^{-1/2}g_{\mathrm{L}}g_{\mathcal{T}}^{-1/2}
    =\widetilde{\mathcal{J}}_{\mathcal{T}}^T\widetilde{\mathcal{J}}_{\mathcal{T}},
    \qquad
    \tau_{\mathcal{T}}:=\frac{1}{K}\operatorname{Tr} R_{\mathcal{T}},
    \label{eq:relative_target_metric}
\end{equation}
Eq.~\eqref{eq:target_metric_conformal_preservation} becomes exact conformal isometry $R_{\mathcal{T}}=\tau_{\mathcal{T}}\mathbb{I}_{E_{\mathcal{T}}}$ ($\widetilde{\mathcal{J}}_{\mathcal{T}}^T\widetilde{\mathcal{J}}_{\mathcal{T}}=\mathbb{I}_{E_{\mathcal{T}}}$ for $\tau_{\mathcal{T}}=1$). Departure from conformal shape fidelity (discriminating for $K\ge 2$) is measured by the scale-free Frobenius defect
\begin{equation}
    \delta_{\mathrm{iso}}
    =\frac{1}{\sqrt{K}}
    \left\|
        \frac{K R_{\mathcal{T}}}{\operatorname{Tr} R_{\mathcal{T}}}-\mathbb{I}_{E_{\mathcal{T}}}
    \right\|_F,
    \label{eq:target_active_isometry_defect}
\end{equation}
whose perturbative condition-number bounds and min-max stability properties are proved in Appendix~\ref{app:target_metric_bounds}. Because no isometry condition is imposed on task-null directions $\ker g_{\mathcal{T}}$ (where task fidelity instead favors compression), strong global anisotropy between $E_{\mathcal{T}}$ and $\ker g_{\mathcal{T}}$ coexists naturally with conformal isometry inside $E_{\mathcal{T}}$.

\section{Conclusion}
\label{sec:conclusion}

We have placed the geometric phase-transition framework of Refs.~\cite{Nordio2026P1,LePeraNordio2026P2} on explicitly typed endpoint and bundle spaces. Representing the layerwise kernel as an exact contraction of the positive block-Gram operator $\mathbf{C}_r$ (and its global sum $\mathbf{N}_{0,L}$), enforcing two-sided congruences in discrete Dyson and continuous bilateral Lyapunov flows, and establishing Riesz parallel transport $P_r=U_r P_{r-1} U_r^T$ together with polar intertwining $[H_r,P_{r-1}]=0$ provide a clean framework for trace-normalized depth blocking $\mathscr{R}_g$, its conditional linear stability boundary $\rho(D\mathscr{R}_g(\rho_0)|_{\mathrm{traceless},\mathcal{T}})=1$, and local target-metric fidelity $g_{\mathrm{L}}=\tau_{\mathcal{T}} g_{\mathcal{T}}$ on target-anchored critical bundles of dimension $K\ge 2$. Throughout, directional alignment of task subspaces, predictive out-of-sample performance, and coarse-grained stability of the full lifted tensor remain distinct empirical questions rather than equivalent definitions.

This typed kinematic structure directly sets the stage for investigating multi-sample block refinement, weight--activity duality, boundary anchoring, and cross-sample holonomies, as well as canonical statistical-mechanical and dynamical mean-field closures of the lifted ensemble.

\appendix
\renewcommand{\thesubsection}{\thesection.\arabic{subsection}}

\section{Block-Gram identity and exact layerwise NTK}
\label{app:block_gram}

For sample $\mu$, the gradient of a scalar output with respect to $W_r$ at fixed ReLU masks has the rank-one form $\nabla_{W_r}f^\mu=c_r^\mu(u_{r-1}^\mu)^T$. Using row-vectorization $\operatorname{rvec}(c_r u^T)=c_r\otimes u$, which is an isometry for the Frobenius inner product, Eq.~\eqref{eq:endpoint_state_transport} gives
\begin{align}
    c_r^\mu\otimes u_{r-1}^\mu
    &=(B_r^\mu b_L)\otimes(F_{r-1}^\mu u_0^\mu)
      =(B_r^\mu\otimes F_{r-1}^\mu)(b_L\otimes u_0^\mu)
      \nonumber\\
    &=\Phi_r^\mu\zeta^\mu.
\end{align}
Therefore,
\begin{align}
    K_r^{\mu\nu}
    &=\langle\nabla_{W_r}f^\mu,\nabla_{W_r}f^\nu\rangle_F
      =(\zeta^\mu)^T(\Phi_r^\mu)^T\Phi_r^\nu\zeta^\nu
      \nonumber\\
    &=(\zeta^\mu)^T\bigl(\Sigma_r^{\mu\nu}\otimes T_r^{\mu\nu}\bigr)\zeta^\nu.
\end{align}
Since $\mathbf{C}_r=[(\Phi_r^\mu)^T\Phi_r^\nu]_{\mu,\nu=1}^M$ is a block Gram matrix, $\sum_{\mu,\nu}(\xi^\mu)^T\mathcal{C}_r^{\mu\nu}\xi^\nu=\|\sum_\mu\Phi_r^\mu\xi^\mu\|^2\ge 0$ for any $\{\xi^\mu\}\subset V_L\otimes V_0$, proving $\mathbf{C}_r\succeq 0$ without requiring off-diagonal blocks to be individually positive.

\section{Controlled discrete Dyson expansions}
\label{app:dyson}

Assume on the relevant polar supports that $G_j^-=\tau_j\mathbb{I}+\varepsilon\Omega_j^-$ and $G_j^+=\tau_j\mathbb{I}+\varepsilon\Omega_j^+$ with $\Omega_j^+=U_j\Omega_j^- U_j^T$.

\emph{Forward pullback.} At first order, an incoming insertion at layer $j$ pulls back as $F_{j-1}^T\Omega_j^- F_{j-1}=(\prod_{m<j}\tau_m)U_{0\to j-1}^T\Omega_j^- U_{0\to j-1}+O(\varepsilon)$, while later scalar layers contribute $\prod_{m>j}\tau_m$. Summing over $j=1,\ldots,r$ gives
\begin{align}
    T_{r+1}
    &=\left(\prod_{m=1}^{r}\tau_m\right)T_1
    +\varepsilon\sum_{j=1}^{r}
    \left(\prod_{\substack{m=1\\m\ne j}}^{r}\tau_m\right)
    U_{0\to j-1}^T\Omega_j^- U_{0\to j-1}+O(\varepsilon^2)
    \nonumber\\
    &=\left(\prod_{m=1}^{r}\tau_m\right)
    \Biggl[
    T_1+\varepsilon\sum_{j=1}^{r}\tau_j^{-1}
    U_{0\to j-1}^T\Omega_j^- U_{0\to j-1}
    \Biggr]+O(\varepsilon^2).
    \label{eq:appendix_forward_dyson}
\end{align}

\emph{Backward push-forward.} Writing $Q_r=B_r^T:V_r\to V_L$ along a support chain satisfying $(\mathbb{I}-A_{j-1})J_j^T B_j=0$, one has $Q_{j-1}=Q_j J_j$ and $\Sigma_r=Q_r Q_r^T$. An outgoing insertion at layer $j>r$ contributes $Q_j\Omega_j^+ Q_j^T=(\prod_{m>j}\tau_m)U_{j\to L}\Omega_j^+ U_{j\to L}^T+O(\varepsilon)$, while layers $r<m<j$ contribute $\prod_{r<m<j}\tau_m$. Summing over $j=r+1,\ldots,L$ yields Eq.~\eqref{eq:controlled_backward_dyson_expansion}.

\section{Continuum limit of the discrete endpoint recursions}
\label{app:continuum_lyapunov}

To connect Eqs.~\eqref{eq:exact_pullback_recursion}--\eqref{eq:exact_pushforward_recursion} to the bilateral equations~\eqref{eq:bilateral_T}--\eqref{eq:bilateral_Sigma} for arbitrary $\dim V_0$ and $\dim V_L$, fix an input reference subspace $E_0\subseteq V_0$ and an output reference subspace $E_L\subseteq V_L$, with isometrically transported fibers $\mathsf{R}_j^F:=U_{0\to j}E_0\subseteq V_j$ ($U_{0\to j}^T U_{0\to j}|_{E_0}=\mathbb{I}_{E_0}$) and $\mathsf{R}_j^B:=U_{j\to L}^T E_L\subseteq V_j$ ($U_{j\to L}U_{j\to L}^T|_{E_L}=\mathbb{I}_{E_L}$). To ensure that the cumulative maps $F_j|_{E_0}$ and $B_j|_{E_L}$ genuinely map onto $\mathsf{R}_j^F$ and $\mathsf{R}_j^B$ via invertible transports, we explicitly assume that at each step: (i) on the forward branch, $H_j$ preserves $\mathsf{R}_{j-1}^F$ and is strictly positive definite (invertible) on $\mathsf{R}_{j-1}^F$, so $F_j(E_0)=\mathsf{R}_j^F$; and (ii) on the backward branch, $(\mathbb{I}-A_{j-1})J_j^T|_{\mathsf{R}_j^B}=0$ and $\widetilde{H}_j:=U_j H_j U_j^T$ preserves $\mathsf{R}_j^B$ and is strictly positive definite on $\mathsf{R}_j^B$, so $B_{j-1}(E_L)=\mathsf{R}_{j-1}^B$.

Under these fiber-invariance and nondegeneracy hypotheses, the synchronized maps
\begin{equation}
    \bar{F}_j=U_{0\to j}^T F_j|_{E_0}\in\operatorname{GL}(E_0),
    \qquad
    \bar{B}_j=U_{j\to L}B_j|_{E_L}\in\operatorname{GL}(E_L)
    \label{eq:appendix_synchronized_cumulative_maps}
\end{equation}
are invertible endomorphisms satisfying exact left recursions $\bar{F}_j=K_{F,j}\bar{F}_{j-1}$ and $\bar{B}_{j-1}=K_{B,j}\bar{B}_j$, with $K_{F,j}=U_{0\to j-1}^T H_j U_{0\to j-1}|_{E_0}\in\operatorname{GL}(E_0)$ and $K_{B,j}=U_{j\to L}\widetilde{H}_j U_{j\to L}^T|_{E_L}\in\operatorname{GL}(E_L)$, while isometric preservation of the fibers guarantees $T_{j+1}|_{E_0}=\bar{F}_j^T\bar{F}_j$ and $\Sigma_j|_{E_L}=\bar{B}_j^T\bar{B}_j$. Defining the right endpoint increments via conjugation on $E_0$ and $E_L$,
\begin{align}
    \mathcal{P}_{F,j}&:=\bar{F}_{j-1}^{-1}K_{F,j}\bar{F}_{j-1}\in\operatorname{GL}(E_0),
    \label{eq:appendix_PF_discrete}\\
    \mathcal{P}_{B,j}&:=\bar{B}_{j-1}^{-1}K_{B,j}\bar{B}_{j-1}\in\operatorname{GL}(E_L),
    \label{eq:appendix_PB_discrete}
\end{align}
gives $\bar{F}_j=\bar{F}_{j-1}\mathcal{P}_{F,j}$ and $\bar{B}_j=\bar{B}_{j-1}\mathcal{P}_{B,j}^{-1}$, so that $T_{j+1}=\mathcal{P}_{F,j}^T T_j\mathcal{P}_{F,j}$ and $\Sigma_j=\mathcal{P}_{B,j}^{-T}\Sigma_{j-1}\mathcal{P}_{B,j}^{-1}$ on $E_0$ and $E_L$. Along a refinement family with $\mathcal{P}_{F,B}(s+ds,s)=\mathbb{I}+A_{F,B}(s)ds+o(ds)$ and $\mathcal{P}_B(s+ds,s)^{-1}=\mathbb{I}-A_B(s)ds+o(ds)$, expanding both congruences to $O(ds)$ yields Eqs.~\eqref{eq:bilateral_T}--\eqref{eq:bilateral_Sigma}, preserving symmetry and positivity identically.

\section{Parallel transport of the critical projector}
\label{app:critical_bundle}

\subsection{Polar kinematics and common reference space}
\label{app:critical_bundle_kinematics}

For a possibly singular Jacobian $J_r:V_{r-1}\to V_r$, the polar factorization $J_r=U_r H_r$ with $H_r=(J_r^T J_r)^{1/2}\ge 0$ has initial and final supports
\begin{equation}
    \mathsf{S}_{r-1}^-=(\ker J_r)^\perp=\overline{\operatorname{Ran} H_r},
    \qquad
    \mathsf{S}_r^+=\overline{\operatorname{Ran} J_r},
    \label{eq:polar_supports_appendix}
\end{equation}
on which $U_r$ is uniquely determined and satisfies $U_r^T U_r=\mathbb{I}_{\mathsf{S}_{r-1}^-}$ and $U_r U_r^T=\mathbb{I}_{\mathsf{S}_r^+}$ (its extension on $\ker J_r$ is never used). Along an admissible support chain $\mathsf{R}_{r-1}\subseteq\mathsf{S}_{r-1}^-$, $\mathsf{R}_r=U_r\mathsf{R}_{r-1}\subseteq\mathsf{S}_r^+$, the cumulative partial isometry $U_{0\to r}=U_r\cdots U_1:\mathsf{R}_0\to\mathsf{R}_r$ ($U_{0\to 0}=\mathbb{I}_{\mathsf{R}_0}$) synchronizes endomorphisms $X_r\in\operatorname{End}(\mathsf{R}_r)$ and typed maps $Y_r:\mathsf{R}_{r-1}\to\mathsf{R}_r$ to $\mathsf{R}_0$ via
\begin{equation}
    \overline{X}_r=U_{0\to r}^T X_r U_{0\to r},
    \qquad
    \overline{Y}_r=U_{0\to r}^T Y_r U_{0\to r-1}.
    \label{eq:synchronized_maps_appendix}
\end{equation}

\subsection{Gap-controlled spectral transport and diagnostics}
\label{app:critical_bundle_stability}

Suppose the synchronized self-adjoint operator $\widehat{\mathcal{A}}_r\in\operatorname{End}(\mathsf{R}_r)$ obeys $\widehat{\mathcal{A}}_r=U_r\widehat{\mathcal{A}}_{r-1}U_r^T$ and possesses an isolated critical cluster separated by a gap $\Delta_{\mathrm{gap}}(r)>0$, enclosed by a contour $\Gamma$. Its Riesz projector is
\begin{equation}
    P_r=\frac{1}{2\pi i}\oint_\Gamma
    \bigl(z\mathbb{I}_{\mathsf{R}_r}-\widehat{\mathcal{A}}_r\bigr)^{-1}\,dz.
\end{equation}
Isometry on the support chain gives $(z\mathbb{I}_{\mathsf{R}_r}-\widehat{\mathcal{A}}_r)^{-1}=U_r(z\mathbb{I}_{\mathsf{R}_{r-1}}-\widehat{\mathcal{A}}_{r-1})^{-1}U_r^T$, whence $P_r=U_r P_{r-1} U_r^T$. Under approximate covariance $\widehat{\mathcal{A}}_r=U_r\widehat{\mathcal{A}}_{r-1}U_r^T+\varepsilon_r$, standard Davis--Kahan subspace perturbation theory \cite{DavisKahan1970} yields
\begin{equation}
    \|P_r-U_r P_{r-1} U_r^T\|
    \lesssim\frac{\|\varepsilon_r\|}{\Delta_{\mathrm{gap}}(r)}.
    \label{eq:gap_projector_bound_appendix}
\end{equation}
In continuous depth, $U(s+ds,s)=\mathbb{I}+ds\,\Omega(s)+o(ds)$ ($\Omega^T=-\Omega$) yields $D_s P=\partial_s P-[\Omega,P]=0$. Using $P_r=U_r P_{r-1} U_r^T$ on $\mathsf{R}_{r-1}$ gives $J_r P_{r-1}-P_r J_r=U_r[H_r,P_{r-1}]$. Four diagnostics separate bundle stability, critical-sector invariance, conformality, and projected commutation:
\begin{align}
    d_P(r)&=\|P_r-U_r P_{r-1} U_r^T\|,\\
    d_H(r)&=\|[H_r,P_{r-1}]\|,\\
    d_{\mathrm{conf}}(r)&=\|P_{r-1}H_r^2 P_{r-1}-\tau_r P_{r-1}\|,\\
    d_{\mathrm{comm}}(r,s)&=\|P_0[\overline{G}_r,\overline{G}_s]P_0\|.
\end{align}

\section{Perturbative bounds and min-max distortion for target-normalized metrics}
\label{app:target_metric_bounds}

In the setting of Sec.~\ref{sec:target_metric_preservation}, suppose that for some $0\le\epsilon<1$,
\begin{equation}
    (1-\epsilon)\tau_{\mathcal{T}} g_{\mathcal{T}}
    \preceq g_{\mathrm{L}}\preceq
    (1+\epsilon)\tau_{\mathcal{T}} g_{\mathcal{T}}
    \qquad\text{on }E_{\mathcal{T}},
    \label{eq:approx_uniform_transfer}
\end{equation}
or equivalently $(1-\epsilon)\tau_{\mathcal{T}}\mathbb{I}_{E_{\mathcal{T}}}\preceq R_{\mathcal{T}}\preceq(1+\epsilon)\tau_{\mathcal{T}}\mathbb{I}_{E_{\mathcal{T}}}$. Then the condition number of $R_{\mathcal{T}}$ satisfies $\kappa(R_{\mathcal{T}})\le(1+\epsilon)/(1-\epsilon)$. For every nonzero $\delta z\in E_{\mathcal{T}}$, the directional relative squared gain
\begin{equation}
    q(\delta z)
    :=\frac{\langle\delta z,g_{\mathrm{L}}\delta z\rangle}
           {\langle\delta z,g_{\mathcal{T}}\delta z\rangle}
\end{equation}
attains minimum $\lambda_{\min}(R_{\mathcal{T}})$ and maximum $\lambda_{\max}(R_{\mathcal{T}})$ with arithmetic mean $\tau_{\mathcal{T}}=K^{-1}\operatorname{Tr} R_{\mathcal{T}}$, so
\begin{equation}
    \lambda_{\min}(R_{\mathcal{T}})\le\tau_{\mathcal{T}}\le\lambda_{\max}(R_{\mathcal{T}}),
    \label{eq:isometry_minmax_bound}
\end{equation}
with equality on both sides if and only if $R_{\mathcal{T}}=\tau_{\mathcal{T}}\mathbb{I}_{E_{\mathcal{T}}}$ ($\delta_{\mathrm{iso}}=0$, non-trivial for $K\ge 2$). Conformally isometric geometry on $E_{\mathcal{T}}$ therefore uniquely minimizes the largest directional distortion relative to $g_{\mathcal{T}}$ and maximizes the weakest transmitted relative gain at fixed mean transmission.

\section{Two-mode check of the centered spectral beta}
\label{app:two_mode}

For a two-dimensional target-active block with eigenvalues $\nu_1,\nu_2>0$, normalized weights $\hat{\nu}_i=\nu_i/(\nu_1+\nu_2)$, and relative gains $q_i=g_i^F-g_i^B$ ($\partial_s\nu_i=q_i\nu_i$),
\begin{align}
    \partial_s\log\hat{\nu}_i
    &=q_i-\frac{\partial_s(\nu_1+\nu_2)}{\nu_1+\nu_2}
     =q_i-(\hat{\nu}_1 q_1+\hat{\nu}_2 q_2),\nonumber\\
    \partial_s\log\frac{\hat{\nu}_1}{\hat{\nu}_2}
    &=q_1-q_2.
\end{align}
Along the depth profile, the equal-weight state $\hat{\nu}_1=\hat{\nu}_2=1/2$ departs from uniformity whenever the differential gain $q_1-q_2$ is nonzero.

\section{Exact cancellation of the scalar isotropic flow}
\label{app:isotropic_cancellation}

Suppose $\partial_s\mathbf{C}=\Gamma(s)\mathbf{C}+\mathbf{S}$ with a sample-common scalar rate $\Gamma(s)$. For fixed $\mathbf{P}_{\mathcal{T}}$, $\partial_s\mathbf{C}_{\mathcal{T}}=\Gamma\mathbf{C}_{\mathcal{T}}+\mathbf{P}_{\mathcal{T}}\mathbf{S}\mathbf{P}_{\mathcal{T}}$ and $\partial_s Z=\Gamma Z+\operatorname{Tr}(\mathbf{P}_{\mathcal{T}}\mathbf{S}\mathbf{P}_{\mathcal{T}})$. By the quotient rule,
\begin{align}
    \partial_s\widehat{\mathbf{C}}_{\mathcal{T}}
    &=\frac{1}{Z}\bigl(\Gamma\mathbf{C}_{\mathcal{T}}+\mathbf{P}_{\mathcal{T}}\mathbf{S}\mathbf{P}_{\mathcal{T}}\bigr)
      -\frac{\mathbf{C}_{\mathcal{T}}}{Z^2}\bigl[\Gamma Z+\operatorname{Tr}(\mathbf{P}_{\mathcal{T}}\mathbf{S}\mathbf{P}_{\mathcal{T}})\bigr]
      \nonumber\\
    &=\frac{\mathbf{P}_{\mathcal{T}}\mathbf{S}\mathbf{P}_{\mathcal{T}}}{Z}
      -\widehat{\mathbf{C}}_{\mathcal{T}}\operatorname{Tr}\!\left(\frac{\mathbf{P}_{\mathcal{T}}\mathbf{S}\mathbf{P}_{\mathcal{T}}}{Z}\right),
\end{align}
canceling $\Gamma\widehat{\mathbf{C}}_{\mathcal{T}}$ identically and proving Eq.~\eqref{eq:normalized_tensor_beta}. If $\mathbf{P}_{\mathcal{T}}(s)$ varies, additional transport terms arise from
\begin{equation}
    \partial_s\mathbf{C}_{\mathcal{T}}
    =\dot{\mathbf{P}}_{\mathcal{T}}\mathbf{C}\mathbf{P}_{\mathcal{T}}
     +\mathbf{P}_{\mathcal{T}}(\partial_s\mathbf{C})\mathbf{P}_{\mathcal{T}}
     +\mathbf{P}_{\mathcal{T}}\mathbf{C}\dot{\mathbf{P}}_{\mathcal{T}},
    \label{eq:appendix_moving_projector_terms}
\end{equation}
which are absorbed covariantly in the parallel-transported frame $D_s P=0$ of Appendix~\ref{app:critical_bundle}.

\section{Kesten assumptions and exponent conventions}
\label{app:kesten}

Consider the scalar stochastic recursion $\nu_{n+1}=A_n\nu_n+B_n$ with independent and identically distributed (i.i.d.) pairs $(A_n,B_n)$ satisfying $A_n>0$, $B_n\ge 0$, $\mathbb{E}\log A<0$, non-arithmetic distribution of $\log A$, $\mathbb{P}(A c+B=c)<1$ for every $c\in\mathbb{R}$ (non-degeneracy), and existence of $p>0$ such that $\mathbb{E}[A^p]=1$, $\mathbb{E}[A^p\log^+ A]<\infty$, and $\mathbb{E}[B^p]<\infty$. Under these classical Kesten--Goldie renewal hypotheses \cite{Kesten1973} (note that mere ergodic stationarity of $(A_n,B_n)$ does not justify the marginal moment equation $\mathbb{E}[A^p]=1$), $\nu_n$ converges in law to a unique stationary variable $\nu$ whose survival tail obeys $\mathbb{P}(\nu>x)\sim C x^{-p}$ ($C>0$) as $x\to\infty$. When $\nu$ additionally admits a sufficiently regular (e.g., ultimately monotone) density $\rho(\nu)$, differentiation gives $\rho(\nu)\sim p C\nu^{-\alpha_{\mathrm{HT}}}$ with density exponent $\alpha_{\mathrm{HT}}=1+p$. In the lognormal example $A=e^X$ with $X\sim\mathcal{N}(m,v)$ ($m<0<v$), $\mathbb{E}[A^p]=\exp(pm+\frac{1}{2}p^2 v)=1$ yields the unique positive root $p=-2m/v$.

\end{document}